\documentclass{aa}  

\usepackage{graphicx}
\usepackage{txfonts}
\usepackage{lipsum}
\usepackage{xcolor}
\usepackage{subcaption}         
\usepackage{lscape}             
\usepackage{placeins}           
                                
\usepackage{keyval}

\usepackage{hyperref}

\begin{document}


    \title{Constraining the population of former companions to young neutron stars with \textit{Gaia} DR4} 

%
%
%

   \author{J. Bravo\inst{1,2}\corrauth{jorgebravomateos@gmail.com},
        A. A. Chrimes\inst{3,1},
        J. H. J. de Bruijne\inst{1}, 
        M. Fraser\inst{4} 
        \and
        E. Albentosa\inst{2}
        }

    \institute{European Space Agency (ESA), European Space Research and Technology Centre (ESTEC), Noordwijk, The Netherlands
         \and
            Department of Computer Science and Technology, Universidad Internacional de La Rioja (UNIR), Logroño, Spain
        \and
            Department of Astrophysics/IMAPP, Radboud University, PO Box 9010, 6500 GL Nijmegen, The Netherlands
        \and
            School of Physics, University College Dublin, Belfield, Dublin 4, Ireland
           }

   \date{Received \today}


\abstract
{Binary population synthesis models predict that core-collapse supernovae disrupt 80\,\% to 90\,\% of massive binary systems, ejecting the surviving companion into the interstellar medium. However, observationally identifying these former companions is challenging due to astrometric error propagation and chance spatial alignments in dense Galactic fields.}
{We aim to empirically test predictions for the outcomes of supernovae in binaries by performing a systematic, 3D retrospective kinematic and photometric search for ejected companions around a sample of 12 young Galactic pulsars using \textit{Gaia} DR4.}
{We developed an automated 3D probabilistic pipeline that replaces deterministic 2D linear tracing with Monte Carlo sampling. For each target, $N=1000$ synthetic clones are drawn from the full 5D \textit{Gaia} DR4 covariance matrix and traced backwards in time from the J2017.5 reference epoch. Missing radial velocities are sampled from disc dispersion models ($\sigma = 30$\,km\,s$^{-1}$). Integrating 3D interstellar extinction maps, we apply intrinsic photometric cuts ($M_G < 5.0$, $(BP-RP)_0 < 1.0$) to isolate massive OB-type survivors. Furthermore, we execute rotational null hypothesis tests ($90^\circ, 180^\circ, 270^\circ$) to rigorously calibrate the background rate of false-positive spatial crossings.}
{Applying our framework to the Vela pulsar (B$0833-45$) with \textit{Gaia} DR4 astrometry yields zero crossings for the previously proposed candidate `Star A' ($P = 0\,\%$), independently confirming our VLT/X-shooter spectroscopic classification as an unrelated M4 dwarf. Around the Crab pulsar (B$0531+21$), the pipeline recovers the optical pulsar counterpart (CM\,Tau) at its historical age ($972$\,yr, $P = 5.32\,\%$) before excluding it. Across our 12 targets, the only field with high-probability H--R filtered crossings is PSR\,J1809$-$1943 (up to $P = 19.94\,\%$ for a known eclipsing binary), where rotational null tests demonstrate that chance alignments in the dense inner Galactic plane reach up to $P \approx 53.3\,\%$. Accounting for this local background noise floor, we report zero (0) robust OB-type former companion candidates in our sample.}
{We observe a total yield of 0 detected companions compared to theoretical expectations ($\sim 6$ expected considering \textit{Gaia} DR4 completeness). Establishing that all spatial overlaps in the sample are statistically indistinguishable from background chance alignments provides a clean, robust empirical constraint. This complete absence indicates that surviving companions are systematically heavily stripped, ejected at sub-dispersion walkaway speeds, or that core-collapse supernovae in massive binaries leave bound systems much more frequently than current population models assume.}


\authorrunning{Bravo et al.}
\titlerunning{Former neutron star companions with \textit{Gaia} DR4}
    
\maketitle
\nolinenumbers
\section{Introduction} \label{sec:intro}

The majority of massive stars are born and evolve in interacting binary or multiple systems \citep[e.g.][]{sana2012binary, sana2014, moe2017mind}. When the primary, more massive component exhausts its nuclear fuel, it undergoes a core-collapse supernova (CCSN), leaving behind a compact remnant, typically a neutron star (NS) or a black hole (BH). Due to sudden mass loss \citep[the `Blaauw kick',][]{blaauw1961,boersma1961} and asymmetric natal kicks imparted to the newborn compact object \citep{hobbs2005, verbunt2017, igoshev2021, disberg2025kick}, population synthesis models predict that between 80\,\% and 90\,\% of these massive binaries are disrupted \citep[e.g.][]{renzo2019massive,chrimes2023detectability}. While recent analysis of \textit{Gaia} DR3 non-single-star orbital solutions has identified a population of wide, detached binary systems containing neutron stars with solar-type companions \citep[e.g.][]{elbadry2024gaia, shariat2026gaia}, demographic modeling indicates that such bound outcomes are rare, representing $<1\,\%$ of all born neutron stars \citep{shariat2026gaia}. Consequently, binary disruption appears to be the dominant evolutionary pathway.

Because the initial mass-ratio distribution strongly favours comparable mass components in massive binaries \citep{moe2017mind}, the ejected secondary companion is typically expected to be a hot, massive O- or B-type star. However, an important caveat to this assumption is that systems with $q \approx 1$ evolve at nearly identical rates. Consequently, the secondary companion may have already evolved off the main sequence by the time the primary undergoes core collapse, expanding into a giant phase or becoming an envelope-stripped star. Such evolved surviving companions would fall outside our photometric OB main-sequence selection window ($M_G < 5.0$\,mag, $(BP-RP)_0 < 1.0$\,mag), providing a potential physical mechanism for the non-detection of OB survivors. Furthermore, stellar evolution and population synthesis simulations indicate that over 90\,\% of these unbound companions are released at low pre-supernova orbital velocities ($v \lesssim 30$\,km\,s$^{-1}$), placing them firmly in the kinematic regime of `walkaway' stars rather than high-velocity runaways \citep{renzo2019massive, chrimes2023detectability}. On the one hand, this low-velocity ejection confines the survivor to the immediate vicinity of the explosion site, substantially reducing the projected search area around the supernova remnant center (e.g. traversing $\lesssim 0.2-1.0$\,pc for remnants aged $\tau \lesssim 10-50$\,kyr). On the other hand, because their space motions are fully consistent with the ambient Galactic thin-disc velocity dispersion ($\sigma_v \approx 10-30$\,km\,s$^{-1}$; \citealt{bensby2014}), their proper motions lack the distinctive kinematic excess of classical runaways, rendering them indistinguishable from the dense stellar background without precise radial velocities and parallax-constrained vector alignments.

\begin{table*}[t]
\caption{Astrometric parameters, estimated distances, and ages for the sample of 12 young Galactic pulsars.}
\label{tab:pulsar_sample}
\centering
\footnotesize
\setlength{\tabcolsep}{4pt}
\begin{tabular}{l c c c c r r c l}
\hline\hline
\textbf{Identifier} & \textbf{RA} ($^\circ$) & \textbf{Dec} ($^\circ$) & \textbf{Parallax} (mas) & \textbf{Distance} (kpc) & \multicolumn{1}{c}{$\mu_{\alpha*}$} & \multicolumn{1}{c}{$\mu_\delta$} & \textbf{Age} & \textbf{Reference} \\
& & & & & \multicolumn{1}{c}{(mas\,yr$^{-1}$)} & \multicolumn{1}{c}{(mas\,yr$^{-1}$)} & (kyr) & \\
\hline
RX\,J1856.5-3754 & 284.15 & $-37.91$ & $8.16 \pm 0.80$ & $0.12 \pm 0.01$ & $325.90 \pm 2.30$  & $-59.20 \pm 2.10$  & $460.0 \pm 50.0$ & \citet{walter2010revisiting} \\
B0833-45 (Vela)  & 128.84 & $-45.18$ & $3.50 \pm 0.20$ & $0.29 \pm 0.02$ & $-49.68 \pm 0.06$   & $29.20 \pm 0.11$   & $11.4 \pm 2.0$   & \citet{fraser2019quick} \\
B1727-47         & 262.93 & $-47.74$ & $1.80 \pm 0.50$ & $0.56 \pm 0.15$ & $73.00 \pm 15.00$   & $-132.00 \pm 14.00$& $50.0 \pm 10.0$  & \citet{shternin2019proper} \\
PSR\,J1809-2332  & 272.46 & $-23.54$ & $0.59 \pm 0.15$ & $1.70 \pm 0.43$ & $12.10 \pm 2.20$    & $-24.10 \pm 4.50$  & $68.0 \pm 5.0$   & \citet{boubert2017kinematically} \\
B0531+21 (Crab)  & 83.63  & $22.01$  & $0.53 \pm 0.06$ & $1.89 \pm 0.21$ & $-11.34 \pm 0.06$   & $2.65 \pm 0.14$    & $0.97 \pm 0.01$  & \citet{fraser2019quick} \\
PSR\,J0248+6021  & 42.08  & $60.36$  & $0.50 \pm 0.20$ & $2.00 \pm 0.80$ & $48.00 \pm 10.00$   & $48.00 \pm 4.00$   & $62.4 \pm 5.0$   & \citet{theureau2011psrs} \\
PSR\,J1809-1943  & 272.46 & $-19.73$ & $0.40 \pm 0.05$ & $2.50 \pm 0.31$ & $-3.79 \pm 0.05$    & $-16.20 \pm 0.10$  & $31.0 \pm 4.0$   & \citet{ding2020magnetar} \\
PSR\,J1709-4429  & 257.43 & $-44.49$ & $0.38 \pm 0.10$ & $2.63 \pm 0.69$ & $12.97 \pm 3.00$    & $0.91 \pm 2.00$    & $17.5 \pm 2.0$   & \citet{devries2021proper} \\
PSR\,J0205+6449  & 31.41  & $64.83$  & $0.31 \pm 0.10$ & $3.23 \pm 1.04$ & $-1.42 \pm 0.30$    & $1.81 \pm 0.30$    & $5.4 \pm 0.5$    & \citet{bietenholz2006proper} \\
B1800-21         & 270.96 & $-21.62$ & $0.26 \pm 0.03$ & $3.85 \pm 0.44$ & $11.60 \pm 1.80$    & $14.80 \pm 2.30$   & $15.8 \pm 2.0$   & \citet{brisken2006proper} \\
PSR\,J1550-5418  & 237.73 & $-54.31$ & $0.17 \pm 0.06$ & $5.88 \pm 2.08$ & $4.80 \pm 0.50$     & $-7.90 \pm 0.30$   & $1.4 \pm 0.5$    & \citet{deller2012proper} \\
PSR\,J1124-5916  & 171.16 & $-59.27$ & $0.16 \pm 0.02$ & $6.25 \pm 0.78$ & $-16.80 \pm 5.20$   & $-12.00 \pm 3.20$  & $2.0 \pm 0.5$    & \citet{long2022proper} \\
\hline
\end{tabular}
\tablefoot{Equatorial coordinates ($\mathrm{RA}$, $\mathrm{Dec}$), trigonometric parallaxes ($\varpi$), distances ($d$), proper motions ($\mu_{\alpha*}$, $\mu_\delta$), and estimated ages ($t_{\mathrm{age}} \pm \sigma_t$) for the target neutron stars are compiled from the dedicated literature references listed in the table (primarily derived from high-precision radio VLBI, \textit{HST}, or pulsar timing astrometry). For targets with well-constrained parallaxes ($\sigma_\varpi / \varpi \le 0.10$), distances are consistent with direct trigonometric inversion ($d = 1/\varpi$), whereas for systems with larger fractional uncertainties or distance estimates tied to associated remnants/clusters, we adopt the published posterior distance bounds cited in the respective works. For the surrounding field star population queried from \textit{Gaia}~DR4 (\texttt{gaiadr4.gaia\_source}, reference epoch J2017.5), we retain sources with reliable parallaxes ($\varpi / \sigma_\varpi > 5$) and sample their distance and astrometric uncertainties probabilistically from the full $5 \times 5$ covariance matrix.}
\end{table*}

Previous searches for surviving companions have focused primarily on identifying runaway or walkaway stars within supernova remnants \citep[SNRs; e.g.][]{kochanek2009, kochanek2018, boubert2017kinematically, fraser2019quick, dincel2015discovery, dincel2024searching, dincel2025hd254577}. Notably, \citet{kochanek2018} performed deep photometric and astrometric searches for ejected companions to the Crab, Cas~A, and SN~1987A progenitors, reporting a complete absence of plausible candidates and placing severe upper limits on the survivor binary mass ratio ($q \le 0.1$). However, SNRs can fade beyond detection limits on relatively short timescales \citep[$\sim 10-100$\,kyr;][]{ranasinghe2023ages}. In this paper, we instead perform a search for former companions by comparing the past trajectories of pulsars with stars in \textit{Gaia} DR4 \citep{gaiamission}. We present an automated, systematic 3D probabilistic search for surviving companions across a sample of 12 young Galactic pulsars.
Our pipeline substitutes 2D deterministic tracing with a 3D Monte Carlo engine, sampling directly from the 5D \textit{Gaia} DR4 astrometric covariance matrix. By integrating 3D interstellar extinction maps (Bayestar and LAMOST-\textit{Gaia}), we derive intrinsic colours and absolute magnitudes to isolate genuine OB-type stars which are both predicted as likely former companions by population synthesis, and are less susceptible to observational biases. They are also intrinsically rarer, reducing the rate of chance crossings. Finally, we implement a null hypothesis test by exploring random pulsar past trajectories (rotated by $90^\circ, 180^\circ, 270^\circ$) to calibrate the background rate of chance geometric crossings in each Galactic field. 

This paper is organised as follows. In Sect.~\ref{sec:methods}, we detail our target pulsar sample, the 3D Monte Carlo architecture, and the photometric extinction framework. In Sect.~\ref{sec:results}, we validate our methodology on the Vela pulsar (B$0833-45$) and present the search results across our 12 targets, including null-hypothesis tests. In Sect.~\ref{sec:xshooter}, we present VLT/X-shooter optical and near-infrared spectroscopy of Vela's `Star A', confirming its nature as an unrelated M4 dwarf with no signatures of supernova pollution. In Sect.~\ref{sec:discussion}, we discuss the physical implications of the observed companion deficit relative to population synthesis predictions. Finally, in Sect.~\ref{sec:conclusions}, we summarize our main conclusions and outline future observational prospects.

\section{Methods} \label{sec:methods}

\begin{figure*}[t]
\centering
\includegraphics[width=0.92\textwidth]{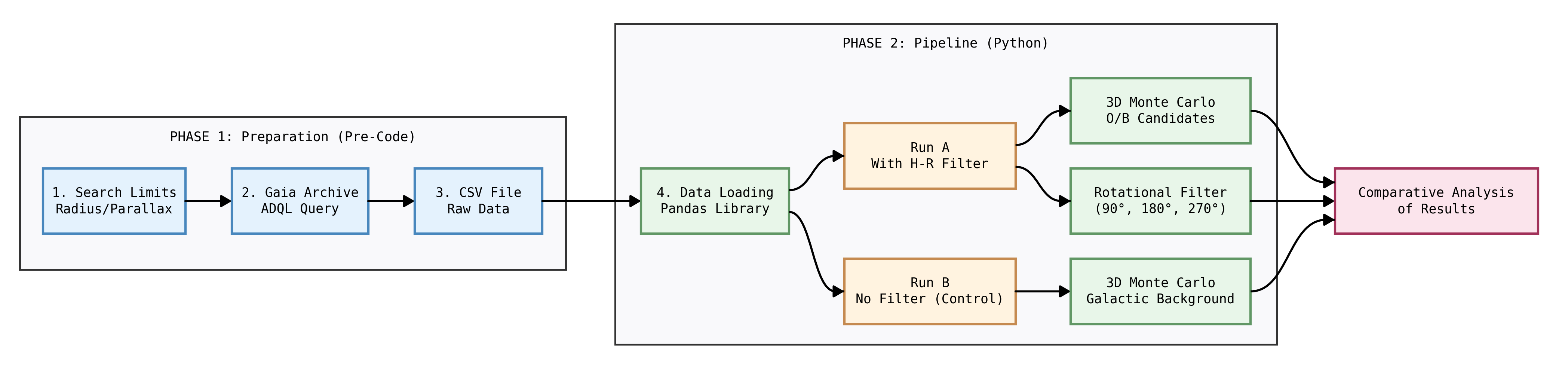}
\caption{General architecture and workflow of the automated retrospective tracing pipeline, structured into Phase~1 (dynamic search-bound calculation and \textit{Gaia} DR4 ADQL data retrieval) and Phase~2 (3D Monte Carlo propagation, 3D dust-corrected H--R filtering, control background runs, and rotational null-hypothesis calibration at $90^\circ, 180^\circ$, and $270^\circ$).}
\label{fig:pipeline_flowchart}
\end{figure*}

In this Section we describe a fully automated Python pipeline to conduct retrospective 3D kinematic tracing of potential companion stars around young neutron stars. The workflow integrates astrometric quality cuts, 3D dust extinction corrections, a probabilistic Monte Carlo engine, and proper-motion vector-rotation control tests to determine the probability of the neutron star and any given star being spatially coincident at some time in the past (see Fig.~\ref{fig:pipeline_flowchart}).

\subsection{Sample selection} \label{subsec:sample}

Because astrometric uncertainties grow as proper motions are propagated back in time, we selected a sample of 12 young Galactic neutron stars (NSs) for our study. We searched the ATNF pulsar catalogue \citep{manchester2005}\footnote{\url{https://www.atnf.csiro.au/research/pulsar/psrcat/}} for objects satisfying the following criteria:

\begin{enumerate}
    \item \textbf{Proper motion measurement:} The pulsar must have a measured proper motion in order to perform backward kinematic tracing.
    \item \textbf{Young age ($\le 1$\,Myr):} Characteristic (spin-down) or associated supernova remnant age $\le 1$\,Myr, limiting the integration baseline and hence error inflation.
    \item \textbf{Proximity ($d \le 6.5$\,kpc):} Selecting nearby pulsars increases the probability that any surviving OB-type companion star remains bright enough ($G \lesssim 18-20$\,mag) to be detected in \textit{Gaia} DR4 under typical Galactic plane interstellar dust extinction.
\end{enumerate}

Additionally, we required that target neutron stars do not reside in globular clusters or bound binary systems, avoiding dynamical multi-body contamination. Our sample comprises the 12 youngest isolated pulsars within 6.5\,kpc that possess reported proper motions, with the vast majority of the sample having characteristic or kinematic ages of a few tens of kiloyears or less (seven targets being $\lesssim 20$\,kyr old, and only RX\,J1856.5$-$3754 exceeding 100\,kyr). Their observational properties, astrometry, distances, and estimated ages are summarized in Table~\ref{tab:pulsar_sample}.

\subsection{Field star query and maximum search radii} \label{subsec:search_radius}

To ensure complete spatial coverage of potential former companions while optimizing \textit{Gaia} archive query efficiency, candidate field stars were extracted from \textit{Gaia} DR4 using target-specific angular search radii. For each target pulsar, the theoretical maximum kinematic angular displacement ($R_{\text{kin,max}}$) was defined from its estimated age ($t_{\text{age}}$), distance ($d$), and an upper bound on the relative ejection velocity ($v_{\text{rel, max}} = 100$\,km\,s$^{-1}$, encompassing slow walkaways and moderate-velocity runaways):
\begin{equation}\label{eq:r_search}
\begin{aligned}
R_{\text{kin,max}} &= \arctan\!\left(\frac{v_{\text{rel, max}} \cdot t_{\text{age}}}{d}\right) \\
&\approx 0.586^\circ \left( \frac{v_{\text{rel, max}}}{100\,\text{km\,s}^{-1}} \right) \left( \frac{t_{\text{age}}}{100\,\text{kyr}} \right) \left( \frac{d}{1\,\text{kpc}} \right)^{-1}.
\end{aligned}
\end{equation}
This physical constraint ensures that any surviving companion ejected within $v_{\text{rel,max}}$ remains contained within our \textit{Gaia} DR4 query cone around the pulsar trajectory (see Table~\ref{tab:filtering_stats}).

\subsection{3D Monte Carlo kinematic propagation} \label{subsec:montecarlo}

\begin{figure*}[t]
\centering
\includegraphics[width=\linewidth]{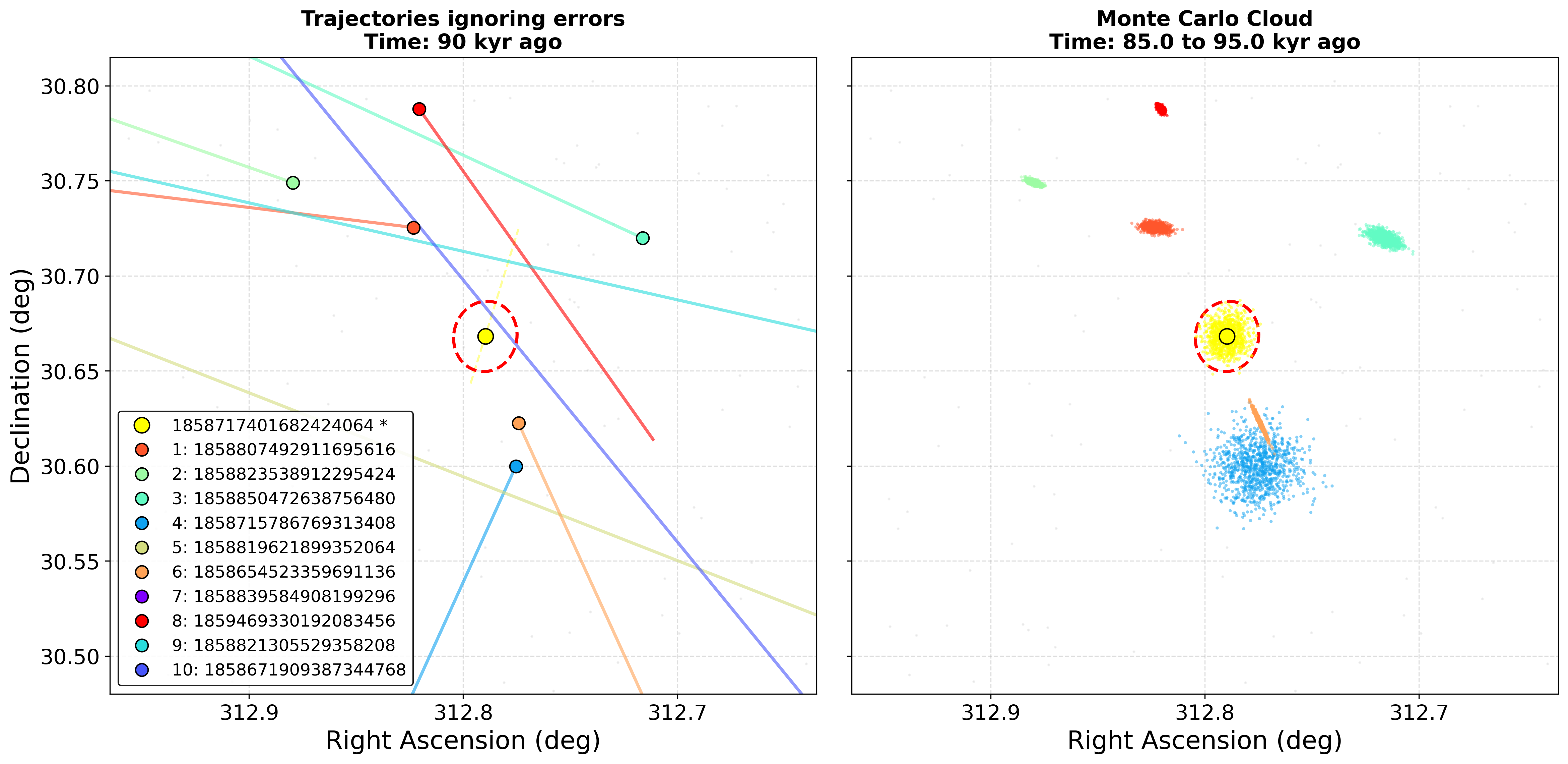}
\caption{Comparison of retrospective kinematic tracing methodologies over 90\,kyr ($t = -90$\,kyr on the left; $t = -85$ to $-95$\,kyr on the right). The deterministic 2D linear vector approach (solid coloured lines on the left) ignores astrometric error expansion, leading to spurious geometric intersections. In contrast, a 3D Monte Carlo framework (point clouds on the right) sampling the full $5 \times 5$ \textit{Gaia} DR4 covariance matrix accurately maps the expansion of the 3D confidence ellipsoid over time.}
\label{fig:montecarlo_vs_exact}
\end{figure*}

To account for the anisotropic spatial expansion and correlations of astrometric error ellipsoids over time, we 
adopt a 3D probabilistic Monte Carlo framework (see Fig.~\ref{fig:montecarlo_vs_exact}). Spherical coordinates are converted into a Cartesian Galactic frame $(X, Y, Z)$. For each target pulsar and candidate field star, we draw $N=1000$ synthetic clones directly from a 5D multivariate Gaussian distribution defined by the full $5 \times 5$ \textit{Gaia} DR4 covariance matrix, preserving all positional and proper motion correlations.

For the radial velocity component ($v_r$), which is rarely available for faint field stars in \textit{Gaia} DR4, setting $v_r = 0$\,km\,s$^{-1}$ would introduce a systematic directional bias. Instead, we sample missing radial velocities for candidate stars from a Gaussian distribution with mean $\mu = 0$\,km\,s$^{-1}$ and dispersion $\sigma = 30$\,km\,s$^{-1}$, matching the typical thin-disc velocity dispersion \citep{carroll2017}. While this distribution aligns well with the expected low ejection velocities of 'walkaway' stars ($v < 30$\,km\,s$^{-1}$), we acknowledge that it may underestimate the line-of-sight component for the highest-velocity runaway companions.

Similarly, because radial velocities for isolated pulsars are unavailable, pulsar $v_r$ values are sampled from the 1D component of the observed Galactic pulsar space velocity distribution \citep[$\sigma_{1\mathrm{D}} \approx 100$\,km\,s$^{-1}$; e.g.][]{hobbs2005, igoshev2021}.

Stellar astrometric parameters are queried from the \texttt{gaiadr4.gaia\_source} catalogue (applying a parallax signal-to-noise cut of $\varpi / \sigma_\varpi > 5$) and propagated backwards in time from the \textit{Gaia} DR4 reference epoch (J2017.5) using the \texttt{PyGaia} library \citep{pygaia}. At each temporal step (sampled at uniform increments of $\Delta t = 100$\,yr across the total kinematic integration time $t_{\text{age}}$, corresponding to $100 - 1000$ temporal epochs per target), the pipeline evaluates the spatial overlap between the 3D uncertainty ellipsoids of the pulsar and each stellar candidate. In each case the uncertainty ellipsoid is defined by the 3D spatial distribution of a cloud of $N$ points, drawn from the Monte Carlo sampling. The median Euclidean separation serves as a statistical metric, while the fraction of overlapping random draws yields the physical crossing probability $P$ at any given epoch. For example, if 10\% of the pulsar random draws lie within the 3$\sigma$ ellipse of a given star at a given time step, and 5\% of the star's random draws lie within the pulsar's 3$\sigma$ ellipse, then the overlap probability is $\sim$0.1$\times$0.05$=0.005$. 

The choice of a uniform temporal step size $\Delta t = 100$\,yr provides fine temporal resolution that prevents any physical encounter from being skipped during backward propagation. Even at a high relative space velocity of $v_{\text{rel}} \approx 100-200\,\mathrm{km\,s^{-1}}$, the physical distance traversed in a single timestep is $\Delta d \approx 0.01-0.02$\,pc. This is insignificant compared to both the physical encounter radius ($r_{\text{enc}} = 10$\,pc) and the multi-parsec extent of the expanded 3D astrometric error ellipsoids, ensuring that any genuine spatial encounter is densely sampled across hundreds to thousands of successive epochs.

\subsection{Photometric selection and 3D dust corrections} \label{subsec:photometry}
Binary population synthesis models predict that surviving secondary stars are typically massive, hot OB spectral types \citep{renzo2019massive, chrimes2023detectability}. To isolate this target population from the dense Galactic background, we apply a photometric filter on intrinsic stellar parameters.

Because most young neutron stars lie near the Galactic midplane, interstellar dust causes substantial optical extinction. We query 3D extinction maps, specifically Bayestar \citep{green2019} and the LAMOST-\textit{Gaia} all-sky map \citep{wang2025allsky}, to evaluate the visual extinction ($A_V$) as a function of distance along each line of sight. These 3D dust models typically carry line-of-sight reddening uncertainties of $\sigma_{E(B-V)} \approx 0.02-0.05$\,mag ($\sigma_{A_V} \lesssim 0.1$\,mag). While 3D dust maps approach asymptotic saturation along heavily obscured low-latitude sightlines at distances $d \gtrsim 3-4$\,kpc (where we adopt the integrated column), our selection thresholds are designed to be extremely conservative. After correcting for extinction, we isolate OB-star candidates by imposing $M_G < 5.0$ and $(BP-RP)_0 < 1.0$ \citep[based on the predicted locations of ejected companions in the Hertzsprung-Russell diagram,][]{chrimes2023detectability}. Because canonical massive OB stars reside at $M_G \lesssim 1.0$ and $(BP-RP)_0 \lesssim 0.0$, localized extinction uncertainties or slight distance saturation remain far too small to push a genuine massive survivor across our rejection boundary.

\subsection{Spatial convergence of past trajectories} \label{subsec:directional_coherence}

Our pipeline evaluates the 3D spatial overlap of retrospective Monte Carlo trajectories at each backward temporal step. For a genuine supernova disruption, both the newly formed neutron star and the ejected companion must originate from a mutual spatial location at the explosion epoch ($t = -t_{\text{enc}}$). 

Rather than enforcing artificial vector alignment cuts, this kinematic condition is naturally embodied by the 3D spatial overlap probability $P_{\text{overlap}}(t)$, defined as the volume overlap integral of their 3D Gaussian position distributions ($N = 1000$ clones per object). Higher probabilities $P_{\text{overlap}}$ at a past epoch inherently identifies trajectories that converge back to a shared spatial origin and diverge toward their present-day observed positions, naturally filtering out the majority of unassociated background interlopers.

We trace each star's spatial trajectory back as far as the age of the supernova remnant ($t_{\text{age}} \pm \sigma_{t}$). During the primary Monte Carlo screening, each clone pair is integrated backwards to an explosion epoch drawn from a Gaussian distribution $\mathcal{N}(t_{\text{age}}, \sigma_{t_{\text{age}}})$. For stars that satisfy our initial overlap criteria, the pipeline then runs a continuous time-series scan across the full window surrounding $t_{\text{age}}$ at uniform increments of $\Delta t = 100$\,yr to trace the complete profile of $P_{\text{overlap}}(t)$ and identify the epoch of closest spatial approach. We do not search for encounters at epochs significantly younger than the remnant age ($t \ll t_{\text{age}}$), as any such crossing would simply correspond to an unrelated field star flying past the pulsar long after the supernova event.

\section{Results} \label{sec:results}

We executed our pipeline across the sample of 12 young pulsars. To evaluate the performance of our photometric filtering, simulations were run both with and without Hertzsprung-Russell diagram cuts (i.e. intrinsic absolute magnitude $M_G < 5.0$\,mag and intrinsic colour $(BP-RP)_0 < 1.0$\,mag). The quantitative reduction of candidates at each stage of the pipeline (from raw \textit{Gaia} DR4 queries to 3D Monte Carlo convergence) is summarized in Table~\ref{tab:filtering_stats}.

\begin{table*}[t]
\caption{Filtering statistics across the population sample and candidate selection in \textit{Gaia} DR4.}
\label{tab:filtering_stats}
\centering
\small
\setlength{\tabcolsep}{5pt}
\begin{tabular}{l c r r r r c}
\hline\hline
\textbf{Target Pulsar} & $\mathbf{R_{\text{kin,max}}}$\tablefootmark{a} & \textbf{Initial Sources}\tablefootmark{b} & \textbf{H--R Filter Cut} & \textbf{Unfiltered 3D} & \textbf{Filtered 3D}\tablefootmark{c} & \textbf{Isolated Candidates} \\
& & (\textit{Gaia} DR4) & ($M_G < 5, (BP-RP)_0 < 1$) & \textbf{MC Overlaps} & \textbf{MC Overlaps} & (Post-Noise Floor) \\
\hline
RX\,J1856.5-3754 & $23.7^\circ$ & 11,457 & 494    & 82    & 0   & 0 \\
B0833-45 (Vela)  & $14.6'$      & 13,915 & 6,318  & 1     & 0   & 0 \\
B1727-47         & $33.1'$      & 98,632 & 42,480 & 2,251 & 11  & 0 \\
PSR\,J1809-2332  & $14.8'$      & 24,131 & 18,810 & 799   & 663 & 0\tablefootmark{d} \\
B0531+21 (Crab)  & $0.2'$       & 4,891  & 2,001  & 1\tablefootmark{e} & 1\tablefootmark{e} & 0 \\
PSR\,J0248+6021  & $11.6'$      & 7,381  & 4,787  & 126   & 92  & 0 \\
PSR\,J1809-1943  & $4.6'$       & 19,940 & 14,788 & 19    & 19  & 0\tablefootmark{d} \\
PSR\,J1709-4429  & $2.5'$       & 13,485 & 8,242  & 15    & 9   & 0 \\
PSR\,J0205+6449  & $0.6'$       & 9,247  & 4,905  & 0     & 0   & 0 \\
B1800-21         & $1.5'$       & 12,589 & 7,058  & 8     & 3   & 0 \\
PSR\,J1550-5418  & $0.1'$       & 14,882 & 10,196 & 0     & 0   & 0 \\
PSR\,J1124-5916  & $0.1'$       & 30,529 & 19,163 & 3     & 0   & 0 \\
\hline
\end{tabular}
\tablefoot{Breakdown of source reduction from raw \textit{Gaia} DR4 queries, application of 3D dust-corrected OB photometric cuts, raw unfiltered Monte Carlo kinematic intersections, and 3D Monte Carlo convergence for OB stars.
\tablefoottext{a}{Theoretical maximum kinematic angular displacement $R_{\text{kin,max}} = v_{\text{rel,max}} t_{\text{age}} / d$ from Eq.~\eqref{eq:r_search} assuming $v_{\text{rel,max}} = 100\,\mathrm{km\,s^{-1}}$.}
\tablefoottext{b}{Raw sources retrieved from \textit{Gaia}~DR4 within a standard conservative search cone (typically $0.5^\circ\text{--}1.0^\circ$ around the pulsar, and $2.0^\circ$ for RX\,J1856.5$-$3754) and bounded by the parallax signal-to-noise cut ($\varpi / \sigma_\varpi > 5$).}
\tablefoottext{c}{Number of stars passing our broad colour-magnitude cut ($M_G < 5.0$, $(BP-RP)_0 < 1.0$) that yielded at least one Monte Carlo clone intersection ($P_{\text{crossing}} > 0$) prior to noise-floor filtering. Because this generous cut encompasses early-type field stars down to early-F dwarfs, high counts along low-latitude fields reflect ambient Galactic disc populations rather than genuine OB stars.}
\tablefoottext{d}{Tentative alignments along the $0^\circ$ trajectory for PSR\,J1809$-$2332 ($P_{\text{peak}} = 0.90\,\%$) and PSR\,J1809$-$1943 ($P_{\text{peak}} = 2.28\,\%\text{--}19.94\,\%$, dominated by A/F-type stars and a known eclipsing binary) fall below the local isotropic background noise floor established by rotational null tests ($P_{\text{noise}}$ up to $53.30\,\%$ in PSR\,J1809$-$1943), yielding zero final isolated candidates.}
\tablefoottext{e}{The single overlap recovered around B0531+21 corresponds to the optical pulsar counterpart itself (CM\,Tau, \textit{Gaia} DR4 3403818172572314624; $P_{\text{peak}} = 5.32\,\%$ at $972$\,yr), which is excluded as a companion candidate.}}
\end{table*}

\subsection{Pipeline verification: The Vela and Crab pulsars} \label{subsec:vela}

To verify the pipeline, we used two well-studied historical supernova remnants as benchmark tests: the Vela pulsar (PSR\,B$0833-45$) and the Crab pulsar (PSR\,B$0531+21$). \citet{fraser2019quick} previously proposed a candidate former companion to Vela designated `Star A' (\textit{Gaia} DR4 5521955992667891584), based on 2D trajectory alignment.

To flag potential spatial encounters across all target fields, our pipeline enforces an initial inclusion threshold of $P_{\text{overlap}} \ge 0.1\,\%$. Here, the intersection probability $P_{\text{overlap}}$ is defined as the mutual fraction of Monte Carlo clones from each object that fall within the $3\sigma$ confidence ellipsoid of the other at a given past epoch, effectively representing the 3D volume overlap integral of their astrometric error distributions. Because $P_{\text{overlap}}(t)$ is evaluated as a discrete tally of Boolean encounter conditions ($d_i(t) \le r_{\text{enc}}$) across a finite sample of $N=1000$ clones on a uniform temporal grid ($\Delta t = 100$\,yr), transitions at low overlap counts ($N_{\text{overlap}} \lesssim 10$) naturally manifest as small discrete steps of size $\Delta P = 1/N = 0.1\,\%$, rather than an analytically smooth continuum. Each individual clone follows a deterministic trajectory with no stochastic diffusion during backward propagation; the apparent roughness in $P_{\text{overlap}}(t)$ arises solely from the discrete Poisson sampling of individual clone entries and exits across the $r_{\text{enc}}$ boundary.

\begin{figure}[b]
\centering
\includegraphics[width=\linewidth]{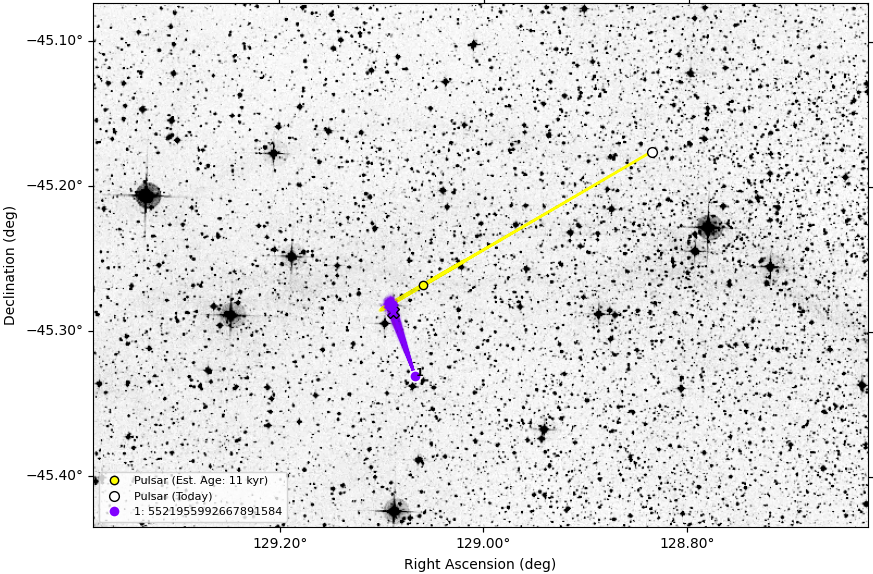}
\caption{Sky-projected (2D) retrospective trajectories for the Vela supernova remnant (PSR\,B$0833-45$, yellow) and `Star A' (\textit{Gaia} DR4 5521955992667891584, purple). Although their past paths intersect in 2D sky projection (motivating its earlier candidacy), incorporating the third spatial dimension via \textit{Gaia}~DR4 astrometry reveals a $5.26\,\sigma$ parallax discrepancy ($d \approx 568$\,pc vs.\ $286$\,pc for Vela), yielding zero 3D spatial overlap ($P = 0\,\%$) and consistent with our VLT/X-shooter classification as an unrelated M4 dwarf.}
\label{fig:vela_benchmark}
\end{figure}

In \textit{Gaia}~DR4, the Vela field yields zero H--R filtered candidates ($P_{\text{peak}} = 0\,\%$). Notably, even in the unfiltered run without photometric cuts, `Star A' (\textit{Gaia} DR4 5521955992667891584) now yields $0\,\%$ crossing and peak probability (Fig.~\ref{fig:vela_benchmark}), confirming purely through improved DR4 astrometry that it is an unassociated field star. Its updated \textit{Gaia}~DR4 parallax ($\varpi = 1.761 \pm 0.263$\,mas, $d \approx 568$\,pc) is inconsistent with the distance to the Vela pulsar ($\varpi = 3.50 \pm 0.20$\,mas, $d \approx 286$\,pc) at the $5.26\,\sigma$ level. Without photometric cuts, only a single faint source (\textit{Gaia} DR4 5521972519702380547, $M_G = 13.88$\,mag) barely grazes the global search boundary ($P_{\text{cross}} = 0.002\,\%$) with $0\,\%$ peak probability.

As an additional astrometric benchmark around the Crab pulsar (B$0531+21$), our \textit{Gaia}~DR4 pipeline independently recovers the optical pulsar counterpart itself (CM\,Tau, \textit{Gaia} DR4 3403818172572314624, which reaches a parallax signal-to-noise ratio of $\varpi / \sigma_\varpi = 9.76$ in DR4) at its exact historical age of $972$\,yr with $P_{\text{peak}} = 5.32\,\%$ ($P_{\text{cross}} = 7.22\,\%$), before excluding it as the pulsar counterpart. No surrounding field stars yield any kinematic intersections, replicating the strict non-detection established by \citet{kochanek2018} and \citet{fraser2019quick}.

\subsection{Full sample} \label{subsec:candidates}

\begin{figure*}[t]
\centering
\begin{subfigure}[b]{0.495\textwidth}
    \centering
    \includegraphics[width=\linewidth]{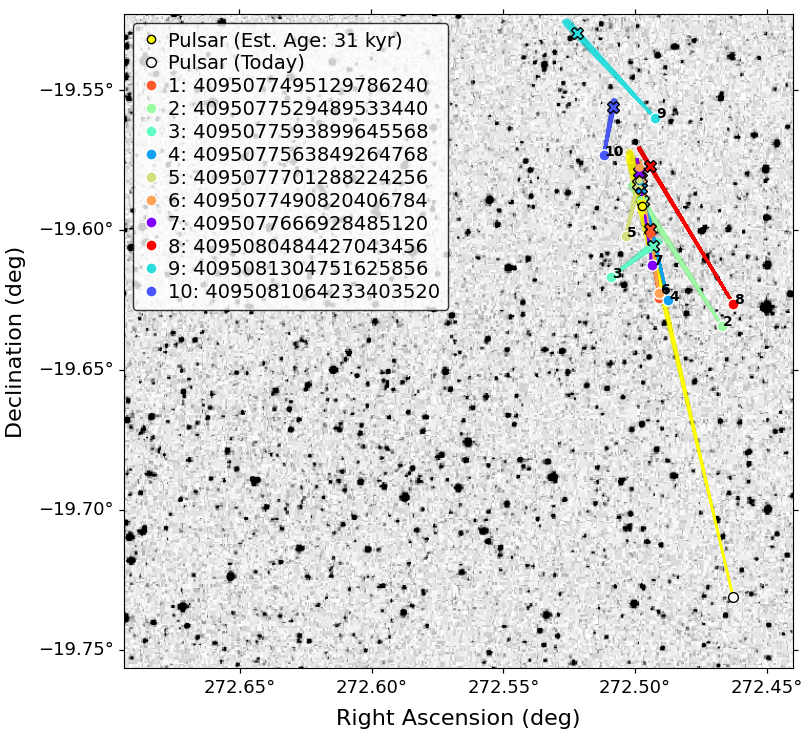}
    \caption{PSR\,J$1809-1943$ ($t_{\mathrm{enc}} = 28.8$\,kyr, $P_{\text{peak}} = 19.94\,\%$)}
    \label{fig:fits_j1809_1943}
\end{subfigure}
\hfill
\begin{subfigure}[b]{0.495\textwidth}
    \centering    \includegraphics[width=\linewidth]{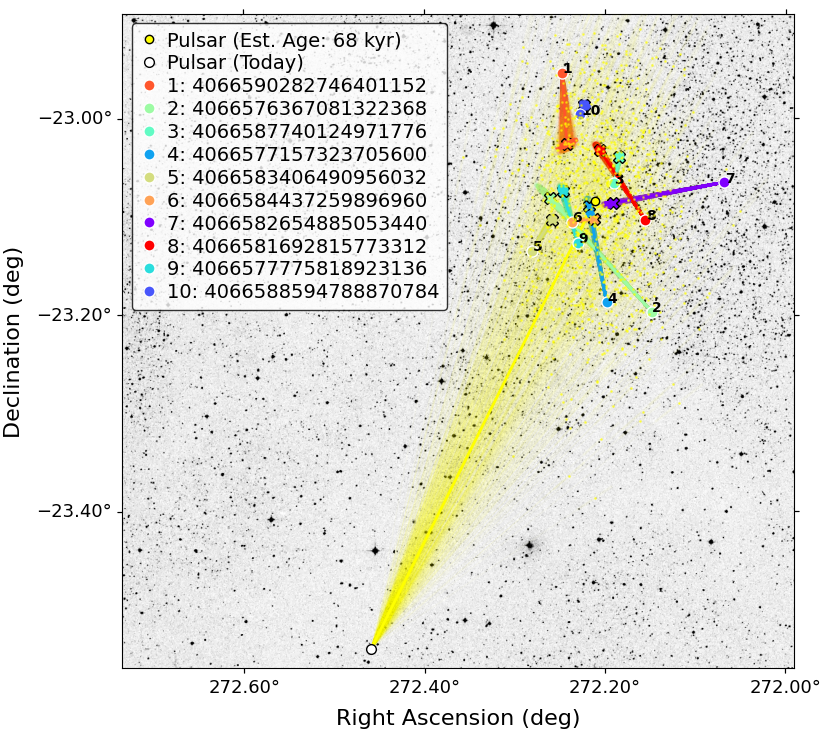}
    \caption{PSR\,J$1809-2332$ ($t_{\mathrm{enc}} = 67.9$\,kyr, $P_{\text{peak}} = 0.90\,\%$)}
    \label{fig:fits_j1809_2332}
\end{subfigure}
\caption{Retrospective 3D Monte Carlo trajectories projected onto optical DSS2-Red images for PSR\,J$1809-1943$ (left) and PSR\,J$1809-2332$ (right) using \textit{Gaia}~DR4. The yellow clouds trace the backward propagation of the pulsar clones from the present epoch (white circle) to the estimated supernova explosion window (yellow circle), while coloured tracks depict the top H--R filtered field star intersections prior to noise-floor calibration.}
\label{fig:tentative_candidates_fits}
\end{figure*}

We next apply our pipeline to the remaining 10 pulsars in the sample. After applying the OB photometric filter ($M_G < 5.0$, $(BP-RP)_0 < 1.0$) along the true (unrotated, $0^\circ$) pulsar proper-motion trajectories, the fields split into three regimes:

\begin{itemize}
    \item \textbf{PSR\,J$1809-1943$:} This dense inner-disc sightline is the only field exhibiting H--R filtered crossings with $P_{\text{peak}} > 1\,\%$. We identify six sources with non-zero peak probability, four of which exceed $2\,\%$ (summarised in Table~\ref{tab:j1809_1943_dr4} and shown in Fig.~\ref{fig:tentative_candidates_fits}, left). Cross-matching against SIMBAD reveals that the top hit (\textit{Gaia} DR4 4095077495129786240, $P_{\text{peak}} = 19.94\,\%$ at $28.8$\,kyr) is a known eclipsing binary (EB*), making it unlikely to represent an unbound single former companion. Moreover, although all four sources satisfy our conservative photometric thresholds, the three highest-probability hits exhibit intrinsic absolute magnitudes and colours ($M_G \approx 2.40\text{--}3.65$\,mag, $(BP-RP)_0 \approx 0.17\text{--}0.45$\,mag) characteristic of A- or F-type dwarfs rather than massive OB stars. Only \textit{Gaia} DR4 4095077563849264768 ($P_{\text{peak}} = 2.28\,\%$, $M_G = 1.15$\,mag, $(BP-RP)_0 = 0.17$\,mag) sits near the late-B/early-A boundary, and benefits from a measured DR4 radial velocity of $v_r = -20.9 \pm 7.0$\,km\,s$^{-1}$.
    \item \textbf{PSR\,J$1809-2332$ and low-probability fields:} Around PSR\,J$1809-2332$ (spin-down age $\sim 68$\,kyr; Fig.~\ref{fig:tentative_candidates_fits}, right), the top H--R filtered crossing is \textit{Gaia} DR4 4066590282746401152 ($P_{\text{peak}} = 0.90\,\%$ at $67.9$\,kyr, $d = 1.62$\,kpc, $M_G = 1.79$\,mag, $(BP-RP)_0 = -0.17$\,mag). PSR\,J$0248+6021$, PSR\,J$1709-4429$, B$1800-21$, and B$1727-47$ yield only low-probability overlaps ($P_{\text{peak}} \le 0.20\,\%$).
    \item \textbf{Zero-overlap fields:} RX\,J$1856.5-3754$, PSR\,J$0205+6449$, PSR\,J$1550-5418$, and PSR\,J$1124-5916$ return zero H--R filtered overlaps with non-zero peak probability.
\end{itemize}

\begin{table*}[t]
\caption{H--R filtered \textit{Gaia} DR4 candidate crossings with $P_{\text{peak}} > 1\,\%$ around PSR\,J$1809-1943$ ($N = 1000$ clones, $\Delta t = 100$\,yr).}
\label{tab:j1809_1943_dr4}
\centering
\small
\setlength{\tabcolsep}{6pt}
\begin{tabular}{l c c c c c c l}
\hline\hline
\textbf{\textit{Gaia} DR4 Source ID} & $\mathbf{P_{\text{peak}}}$ (\%) & $\mathbf{P_{\text{cross}}}$ (\%) & $\mathbf{t_{\text{enc}}}$ (kyr) & $\mathbf{d}$ (pc) & $\mathbf{M_G}$ (mag) & $\mathbf{(BP-RP)_0}$ (mag) & \textbf{Notes / SIMBAD} \\
\hline
4095077495129786240 & 19.94 & 6.60 & 28.8 & 1910 & 3.48 & 0.45 & Eclipsing binary (EB*) \\
4095077529489533440 & 10.23 & 0.97 & 31.5 & 1709 & 3.65 & 0.40 & No SIMBAD entry \\
4095077593899645568 &  7.64 & 1.30 & 27.8 & 2438 & 2.40 & 0.17 & No SIMBAD entry \\
4095077563849264768 &  2.28 & 1.84 & 32.8 & 2475 & 1.15 & 0.17 & DR4 $v_r = -20.9 \pm 7.0$\,km\,s$^{-1}$ \\
\hline
\end{tabular}
\tablefoot{The remaining two H--R filtered overlaps with non-zero peak probability for PSR\,J$1809-1943$ (\textit{Gaia} DR4 4095077701288224256 and 4095077490820406784) yield noise-level peak probabilities of $0.15\,\%$ ($32.9$\,kyr) and $0.0024\,\%$ ($33.8$\,kyr), respectively.}
\end{table*}

\subsection{Null hypothesis tests and noise floor calibration} \label{subsec:null_hypothesis}

To establish a quantitative baseline for chance spatial alignments in the dense Galactic plane, we implemented a null hypothesis test across our sample. For each pulsar, we generated three 'random' proper motion vectors by rotating the observed proper motion vector by $90^\circ$, $180^\circ$, and $270^\circ$. These trajectories were propagated through the identical 3D Monte Carlo spatial kinematic tracing and 3D dust extinction filtering pipeline as described above.

Across all 12 target fields, kinematic 3D Monte Carlo backward tracing prior to any photometric cuts identifies up to $>2200$ geometric spatial overlaps per field (Table~\ref{tab:filtering_stats}), dominated by cool, low-mass Galactic disc dwarfs. Applying our intrinsic photometric filter ($M_G < 5.0$, $(BP-RP)_0 < 1.0$) drastically reduces this background contamination to $0\text{--}663$ stars per target that exhibit at least one clone coincidence ($P_{\text{crossing}} > 0$) at the same backward epoch $t$ within our $10$\,pc encounter sphere. The vast majority of these intermediate overlaps carry negligible probabilities ($P_{\text{peak}} \lesssim 0.2\,\%$), reflecting incidental encounters with the crowded Galactic disc population at large distances.

Tracing random trajectories rotated by $90^\circ$, $180^\circ$, and $270^\circ$ through the same OB-selected population yields isotropic background candidate counts whose peak encounter probabilities match or exceed those along the physical ($0^\circ$) trajectories. In typical Galactic fields, rotated control paths produce a background noise floor of $P_{\text{noise}} \approx 0.1\,\%\text{--}0.9\,\%$ (for instance, $P_{\text{peak}} \le 0.30\,\%$ around PSR\,J$1709-4429$, matching its $0^\circ$ hits of $P_{\text{peak}} \le 0.20\,\%$). Crucially, in the dense inner-disc sightline of PSR\,J$1809-1943$, the $90^\circ$ control trajectory alone produces chance geometric intersections reaching peak probabilities of $53.30\,\%$ (\textit{Gaia} DR4 4095054955145904896 at $33.1$\,kyr) and $10.52\,\%$ (\textit{Gaia} DR4 4095055878544757632 at $33.9$\,kyr), well above every $0^\circ$ crossing in Table~\ref{tab:j1809_1943_dr4}. Similarly, for PSR\,J$1809-2332$, the top $0^\circ$ crossing ($P_{\text{peak}} = 0.90\,\%$ at $67.9$\,kyr) sits entirely within the local background noise floor ($P_{\text{noise}} \approx 0.9\,\%$). While one might invoke a timing argument to boost confidence when a peak encounter occurs near the nominal pulsar characteristic age ($\tau = 68.0$\,kyr for PSR\,J$1809-2332$, or $\tau = 31.0$\,kyr for PSR\,J$1809-1943$), this alignment must be interpreted with caution: characteristic spin-down ages ($\tau_c = P/2\dot{P}$) carry inherent systematic uncertainties, and more importantly, the spatial volume of the 3D error ellipsoids expands substantially with lookback time, naturally predisposing chance interlopers to graze the error boundaries near those epochs. Consequently, none of the tentative candidates in our \textit{Gaia}~DR4 sample are statistically significant against the local Galactic background noise floor, yielding zero robust OB-type former companions.

\begin{figure*}[t]
\centering
\includegraphics[width=18.5cm]{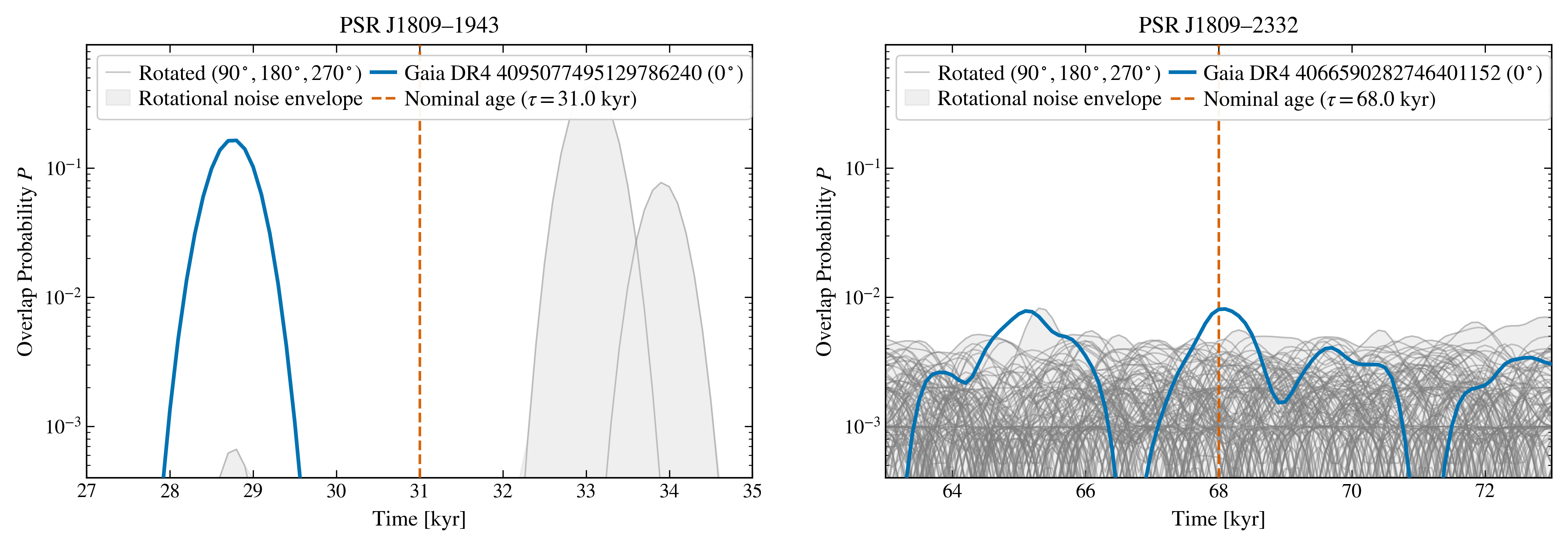}
\caption{Evolution of the 3D spatial encounter probability $P_{\text{overlap}}(t)$ as a function of backward integration time for the top $0^\circ$ candidate crossing (thick blue curves) in PSR\,J$1809-1943$ (\textbf{left}, \textit{Gaia} DR4 4095077495129786240) and PSR\,J$1809-2332$ (\textbf{right}, \textit{Gaia} DR4 4066590282746401152). Thin grey curves and the shaded grey envelope delineate the false-positive noise floor generated by unphysical control trajectories rotated by $90^\circ$, $180^\circ$, and $270^\circ$. Vertical dashed orange lines denote the nominal spin-down characteristic ages ($\tau = 31.0$\,kyr and $\tau = 68.0$\,kyr, respectively). In both cases, the crossings along the real physical path fall within the local background level of chance geometric alignments.}
\label{fig:pulsars_rotation}
\end{figure*}

In Fig.~\ref{fig:pulsars_rotation}, we compare the temporal evolution of $P_{\text{overlap}}(t)$ for the top $0^\circ$ crossing against the rotated control trajectories ($90^\circ$, $180^\circ$, and $270^\circ$) in PSR\,J$1809-1943$ (left) and PSR\,J$1809-2332$ (right). Around PSR\,J$1809-1943$, the top $0^\circ$ hit (\textit{Gaia} DR4 4095077495129786240, a known eclipsing binary) peaks near $28.8$\,kyr, well below the $90^\circ$ rotational noise envelope peaking at $P_{\text{noise}} = 53.30\,\%$ near $33$\,kyr. Around PSR\,J$1809-2332$, the top $0^\circ$ crossing (\textit{Gaia} DR4 4066590282746401152) exhibits multiple transient peaks (notably near $65.2$\,kyr and at the nominal age $\tau = 68.0$\,kyr with $P_{\text{peak}} = 0.90\,\%$) separated by brief dips. Because this field star lacks a radial velocity measurement in \textit{Gaia}~DR4, its sampled line-of-sight velocity dispersion elongates its 3D error volume into a highly eccentric ellipsoid that shears obliquely across the $r_{\text{enc}} \le 10$\,pc encounter sphere, while low-number Poisson sampling ($N_{\text{overlap}} \lesssim 9$ out of $1000$ clones) introduces stochastic fluctuations along its profile. Throughout the entire integration window, its trajectory remains embedded within the grey rotational noise envelope.

\begin{figure*}[t]
\centering
\includegraphics[width=\textwidth]{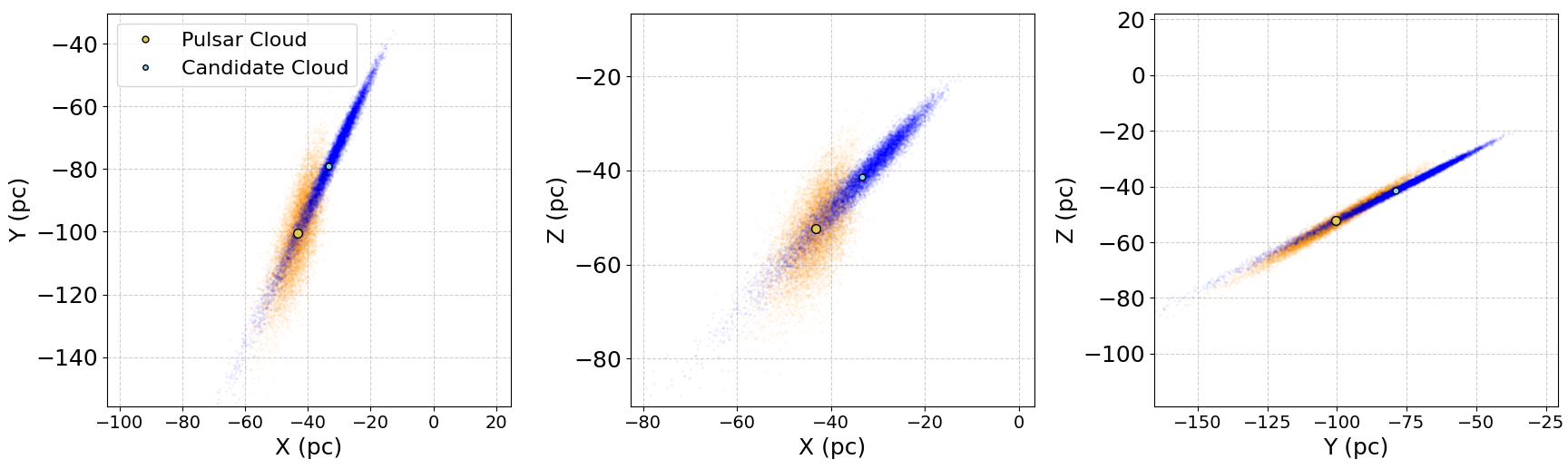}
\caption{Illustrative \textit{Gaia}~DR3 example showing orthogonal 2D Cartesian projections ($X\text{--}Y$, $X\text{--}Z$, and $Y\text{--}Z$) of the 3D Monte Carlo encounter between RX\,J$1856.5-3754$ (orange cloud) and the unfiltered geometric interloper \textit{Gaia} DR3 6235993687148311808 (blue cloud) at $t = -505$\,kyr ($P = 11.39\,\%$). Circles mark the geometric centroids of each distribution. The elongated dispersion along the line of sight illustrates covariance inflation over $\sim 0.5$\,Myr, demonstrating the necessity of our H--R photometric cuts to reject random crossings of faint background sources.}
\label{fig:3d_j1856}
\end{figure*}

\section{X-Shooter spectroscopy of Star A}\label{sec:xshooter}

We obtained a spectrum of the Vela former companion candidate `Star A' on 2025 May 3, using the ESO Very Large Telescope instrument X-shooter, mounted on UT3. X-shooter is an echelle spectrograph, with three arms (UVB, VIS and NIR) that cover the ranges 300-560, 560-1024 and 1024-2480 nm respectively. A 1.0\arcsec\ slit was used for the UVB arm, while a 0.9\arcsec\ slit was used for the other two. Exposure times of 8$\times$ 580~s (UVB), 8$\times$ 643~s (VIS) and 16$\times$ 300~s (NIR) were used, while on-slit nodding was employed to remove the sky background. These data were reduced using the standard X-shooter pipeline (version 3.6.1) running under the ESO Common Pipeline Library. The S/N in the extracted spectrum was $\sim$10 in the VIS arm and $\sim18$ in the NIR arm (the S/N in the UVB arm is low, and varies substantially with wavelength).

\begin{figure*}
    \centering
    \includegraphics[width=1\linewidth]{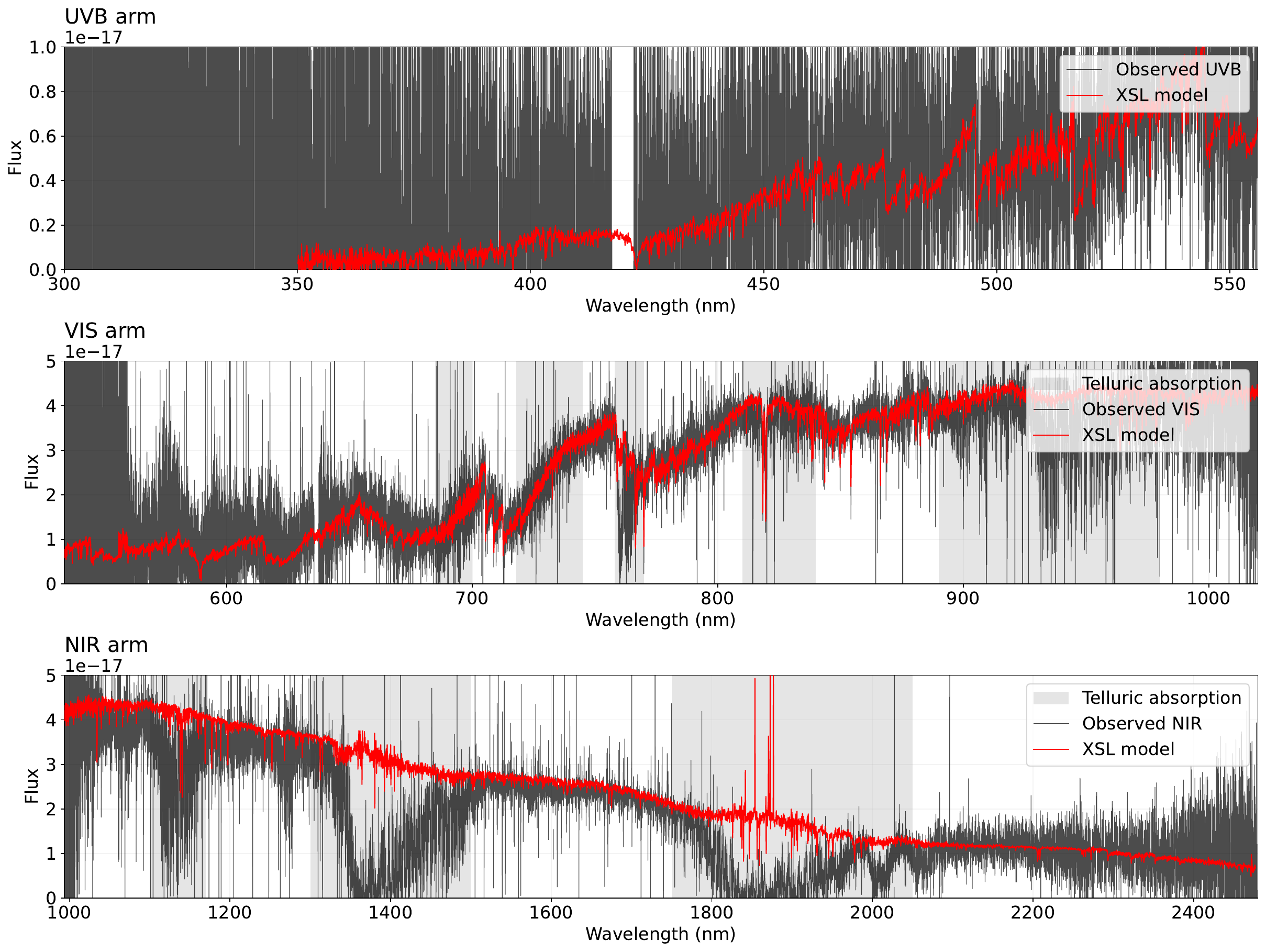}
    \caption{X-shooter spectrum of Star A, compared to the best fitting spectral template (HIP 103039) from the X-shooter spectral library.}
    \label{fig:xsh}
\end{figure*}

To characterise Star A, we compared the observed X-shooter spectrum with empirical stellar templates from the X-shooter Spectral Library (XSL DR3; \citealp{Verro22}). The templates were convolved with Gaussian kernels to match the nominal spectral resolution of each X-shooter arm. Each template was then scaled to match the spectrum of Star A over the 600–950 nm wavelength range of the VIS arm, masking bad pixels and regions of significant telluric absorption. For each template, the radial velocity and multiplicative flux scaling factor were optimised through uncertainty-weighted $\chi^2$ minimisation. The best-fitting template corresponds to HIP 103039, an M4 dwarf with an effective temperature of approximately 3200 K \citep{Fouque18}, and a radial velocity offset of $\sim$20 km~s$^{-1}$, as shown in Fig. \ref{fig:xsh}.

We examined the spectrum of Star A for any peculiarities that may indicate it was polluted by a nearby SN. The strongest absorption lines in its spectrum from Ca and Na appear similar to those in HIP 103039, while we do not see any evidence for velocity shifts, broadening, or other lines (for example Li at 6708 \AA) that may be associated with SN ejecta.

\section{Discussion} \label{sec:discussion}

Predictions for the number of former companions expected to be detectable with \textit{Gaia}~DR4, based on observational completeness and binary population and spectral synthesis \citep[BPASS;][]{eldridge2017binary} predictions, were published by \citet{chrimes2023detectability}. For the nearest pulsars younger than $10^{5}$\,yr, \textit{Gaia}~DR4 is expected to achieve a $\sim 50\,\%$ detection rate for unbound companions. This estimate accounts for \textit{Gaia}'s proper motion precision, intrinsic companion luminosity distributions, and line-of-sight Galactic dust extinction. Consequently, for our target sample of 12 young pulsars, an initial yield of approximately 6 detectable former companions is theoretically predicted. 

However, our systematic \textit{Gaia}~DR4 search isolates no statistically significant OB-type former companions. Across the 12 target fields, tentative H--R filtered crossings—such as \textit{Gaia} DR4 4066590282746401152 around PSR\,J$1809-2332$ ($P_{\text{peak}} = 0.90\,\%$) and the four $P_{\text{peak}} = 2.28\,\%\text{--}19.94\,\%$ hits around PSR\,J$1809-1943$ (dominated by a known eclipsing binary and A/F-type stars)—fall entirely below the local isotropic background noise floor ($P_{\text{noise}} \approx 0.1\,\%\text{--}0.9\,\%$ in typical fields, and up to $53.3\,\%$ in the crowded inner-disc sightline of PSR\,J$1809-1943$; Sect.~\ref{subsec:null_hypothesis}), resulting in a net yield of zero robust OB-type companions. This apparent deficit is entirely consistent with previous searches for runaway companions in supernova remnants \citep{boubert2017kinematically, fraser2019quick, dincel2015discovery, dincel2024searching, dincel2025hd254577}. Across these literature studies, an aggregate of $\sim 5\text{--}7$ candidate companions were identified from a combined sample of $\approx 23$ unique supernova remnants (accounting for overlapping targets such as S147 and Crab), representing a nominal detection rate of $\sim 20\text{--}30\,\%$. Within binomial Poisson uncertainties, this is compatible with our noise-calibrated yield of $0/12$.

Crucially, among the systems in our sample with catalogued supernova remnants, our results are in direct agreement with prior literature: for the Vela pulsar (B$0833-45$), \textit{Gaia}~DR4 astrometry yields $P = 0\,\%$ for the proposed `Star A' \citep{fraser2019quick} (whose nature as an unassociated M4 dwarf is independently confirmed by our VLT/X-shooter spectrum in Sect.~\ref{sec:xshooter}), while for the Crab pulsar (B$0531+21$), we replicate the strict non-detection of surrounding companions established by \citet{kochanek2018} and \citet{fraser2019quick}. Similar null results have been reported in searches for former companions to Galactic magnetars \citep{sherman2024magnetars}.

\subsection{Astrometric sensitivity and detection limits} \label{subsec:sensitivity}

To verify that the reported deficit of surviving companions is not an artifact of observational selection bias or distance-induced error expansion, we evaluated the astrometric completeness of our pipeline across the full distance range of our sample. While nearby systems ($d \sim 1.5$\,kpc) yield exceptionally bright targets ($G \sim 12-14$\,mag), our sample extends out to $d \approx 6.25$\,kpc (PSR~J$1124-5916$ and PSR~J$1550-5418$). 

At this maximum distance ($d \approx 6.25$\,kpc, distance modulus $\mu \approx 13.98$\,mag), an intermediate main-sequence B-type star with intrinsic absolute magnitude $M_G \approx +1.0$\,mag (or a massive O-type star with $M_G \le -2.0$\,mag) subject to substantial Galactic disc extinction ($A_G \approx 2.5-3.0$\,mag) exhibits an apparent magnitude of $G \approx 17.5-18.0$\,mag (and $G \lesssim 15.0$\,mag for O stars). Because \textit{Gaia}~DR4 achieves robust astrometric completeness down to $G \approx 20.5$\,mag, even the lower-mass end of our target OB population remains well within the astrometric detection threshold throughout our entire volume. At $G \sim 18$\,mag, typical \textit{Gaia}~DR4 proper motion uncertainties remain well constrained ($\sigma_\mu \lesssim 0.2-0.4$\,mas\,yr$^{-1}$).

When propagating these astrometric uncertainties backwards over the relatively short remnant lifetimes of our targets ($t_{\text{age}} \sim 2-70$\,kyr), the resulting $3\sigma$ Monte Carlo spatial uncertainty ellipsoids expand to characteristic semi-major axes of only a few parsecs. We verified via synthetic clone injections that if a genuine, co-spatial OB companion were present along any of our sightlines—even at the maximum distance of $d \approx 6$\,kpc—its trajectory would intersect the pulsar trajectory with co-incident spatial centroids at the supernova epoch ($d_{\text{min}} \approx 0$\,pc). In such a co-origin scenario, the high-density cores of both error ellipsoids overlap directly, yielding substantial 3D spatial overlap probabilities ($P_{\text{overlap}} \sim 15-50\,\%$), well above the empirical background noise floor ($P_{\text{noise}} \approx 0.2-0.9\,\%$). 

By contrast, the low probabilities exhibited by the tentative crossings in typical fields such as PSR\,J$1809-2332$ ($P_{\text{peak}} = 0.90\,\%$) or PSR\,J$0248+6021$, PSR\,J$1709-4429$, B$1800-21$, and B$1727-47$ ($P_{\text{peak}} \le 0.20\,\%$) occur because their mean trajectory centroids do not intersect centrally in 3D space. Instead, their mean paths pass at finite separations ($d_{\text{min}} \gtrsim 20\text{--}30$\,pc), and the non-zero overlap arises solely because the elongated $2\sigma\text{--}3\sigma$ radial tails of their error ellipsoids tangentially graze the $r_{\text{enc}} \le 10$\,pc encounter sphere. Even in the dense inner-disc sightline of PSR\,J$1809-1943$, where four H--R filtered sources reach $P_{\text{peak}} = 2.28\,\%\text{--}19.94\,\%$, the $90^\circ$ rotated control trajectory produces geometric interlopers with up to $P_{\text{peak}} = 53.30\,\%$, demonstrating that such overlaps are governed by local field crowding rather than true physical association.

Furthermore, the intrinsic kinematic properties of massive OB stars play a crucial role in limiting background confusion. Being part of the dynamically young Galactic thin-disc population, OB stars exhibit a characteristic velocity dispersion of only $\sigma_v \approx 10-20\,\mathrm{km\,s^{-1}}$ \citep[e.g.][]{bensby2014, robin2003besancon}, substantially lower than that of older, low-mass field stars ($\sigma_v \gtrsim 40-60\,\mathrm{km\,s^{-1}}$). However, due to the high stellar density of the Galactic plane, random field stars still occasionally mimic a kinematic intersection by chance. As demonstrated by our rotational null-hypothesis tests in Sect.~\ref{subsec:null_hypothesis}, these chance geometric alignments generate an isotropic noise floor reaching up to $P_{\text{noise}} \approx 0.9\,\%$ in typical fields and $53.30\,\%$ in the inner Galactic plane (PSR\,J$1809-1943$), absorbing all tentative crossings and confirming that the observed paucity of surviving companions is a genuine astrophysical phenomenon rather than an artifact of observational error expansion or field crowding.

Crucially, discovering fewer candidates than theoretically expected represents a significantly more robust result than finding an excess. While an overabundance of candidate stars could easily be dismissed as spurious contamination from random geometric crossings in the dense Galactic plane, a deficit of detections reveals a genuine tension between binary population synthesis models and observations. 

To illustrate the critical interplay between long-baseline error expansion and photometric filtering, Fig.~\ref{fig:3d_j1856} displays an illustrative \textit{Gaia}~DR3 example of the orthogonal 3D Cartesian projections ($X\text{--}Y$, $X\text{--}Z$, and $Y\text{--}Z$) for the oldest pulsar in our sample, RX\,J$1856.5-3754$ ($\tau \approx 460$\,kyr), during an unfiltered control run ($P = 11.39\,\%$ at $t = -505$\,kyr). In \textit{Gaia}~DR4, propagating astrometric covariance matrices over nearly half a million years similarly inflates the $3\sigma$ Monte Carlo volume across tens of parsecs along the line of sight, producing a high-probability geometric overlap ($P = 16.87\,\%$ at $t = -410$\,kyr) with the background source \textit{Gaia} DR4 6049894888812903424. However, our 3D dust-corrected photometric filter identifies this interloper as an intrinsically faint, cool dwarf ($M_G \approx 16.2$\,mag), automatically rejecting it and reducing the post-filter overlap count to zero (Table~\ref{tab:filtering_stats}).

\subsection{Physical interpretations of the companion deficit} \label{subsec:physical_mechanisms}
While a detailed exploration of the origin of the observed discrepancy between theory and observations is beyond the scope of this work, we propose three broad categories of physical mechanisms below that could explain these results.
\begin{enumerate}
    \item \textbf{Lower companion masses:} Surviving secondary stars may be systematically less massive and less luminous than predicted by standard initial mass-ratio distributions \citep{moe2017mind}, and the outcomes of supernovae in binaries in population synthesis. Fainter stars may be rejected by our pipeline as likely chance crossings, or not even be detected by {\em Gaia}.
    \item \textbf{Sub-dispersion ejection velocities:} Ejection velocities may be systematically lower than predicted by binary population synthesis models \citep{renzo2019massive}, yielding a dominant fraction of `walkaway' survivors ($v \lesssim 30$\,km\,s$^{-1}$). Importantly, our pipeline directly tests this scenario: because our backward kinematic integration imposes an upper bound of $v_{\text{rel,max}} = 100$\,km\,s$^{-1}$ without any minimum velocity threshold, it naturally encompasses the entire low-velocity walkaway regime ($0 \le v \le 30$\,km\,s$^{-1}$). While such low proper motions are well within the instrumental measurement precision of \textit{Gaia} DR4 ($\sigma_\mu \lesssim 0.1$\,mas\,yr$^{-1}$), the absence of significant OB overlaps demonstrates that our null results cannot simply be attributed to companions masquerading as walkaways. Instead, if low-velocity survivors are present, their kinematic trajectories are either lost in the ambient thin-disc velocity dispersion ($\sigma \approx 20-30$\,km\,s$^{-1}$) or their mass distribution is skewed towards lower-mass, non-OB spectral types.
    \item \textbf{Higher binary survival fraction and favorable orbital geometry:} A larger fraction of massive binaries than traditionally assumed ($> 10-20\,\%$) may remain bound post-supernova. System survival is favored when the mass lost in the explosion is below the Blaauw disruption threshold ($\Delta M < [M_1 + M_2]/2$) and the natal kick vector is fortuitously oriented antiparallel to the orbital velocity vector at the moment of core collapse, thereby reducing the net orbital energy \citep{hills1983, brandt1995}. 
    Furthermore, neglecting rapid stellar rotation introduces key physical and observational biases. During pre-supernova Roche-lobe overflow, the secondary star accretes substantial angular momentum, spinning up to near-critical rotational velocities ($v_{\text{rot}} \gtrsim 200-400$\,km\,s$^{-1}$, giving rise to Be-type stars or rapid rotators; \citealt{pols1991, demink2013}). Rapid rotation induces structural flattening and gravity darkening \citep{vonzeipel1924}, which can shift the star's apparent effective temperature and luminosity on the Hertzsprung--Russell diagram depending on the viewing angle. However, gravity darkening alters apparent colours by at most $\Delta(BP-RP)_0 \sim 0.1-0.2$\,mag. Because a random sample is geometrically far more likely to be viewed closer to equator-on than pole-on, and our photometric selection thresholds ($M_G < 5.0$, $(BP-RP)_0 < 1.0$) extend well below canonical OB boundaries, von Zeipel gravity darkening remains too modest to push genuine OB companions out of our candidate window and cannot account for a population-wide deficit. Concurrently, tidal locking and rapid progenitor rotation can align the natal kick relative to the orbital plane, substantially altering the post-supernova bound-system probability compared to non-rotating models.
    
\end{enumerate}

Furthermore, pre-supernova binary mass transfer significantly alters both the internal structure and surface properties of the secondary star \citep{clark2014vlt, renzo2019massive, jin2026comprehensive}. As demonstrated by the extensive Galactic binary evolution grid of \citet{jin2026comprehensive}, mass gainers often undergo envelope helium and nitrogen enrichment while exhibiting extended blue or yellow supergiant phases during core helium burning.
While CNO surface enrichment (such as nitrogen enhancement from accreted material) alters detailed stellar spectra, N-enriched B-type stars retain broad-band optical colours virtually identical to standard B-type stars, leaving their placement on the Hertzsprung--Russell diagram largely unperturbed. Similarly, although the direct impact of the supernova ejecta and shock heating can violently inflate and brighten a surviving companion \citep[e.g.][]{marietta2000, hirai2018, ogata2021}, this thermal perturbation is transient; the inflated envelope relaxes back to thermal equilibrium on a Kelvin--Helmholtz timescale of $\tau_{\mathrm{KH}} \lesssim 10^3\text{--}10^4$\,years. Because the vast majority of our target remnants have ages comparable to or exceeding $\sim 10^4$\,yr, shock-induced photometric peculiarities should be largely dissipated, ensuring that surviving massive companions appear near their canonical main-sequence positions and comfortably within our broad photometric selection window.

\begin{figure*}[t]
\centering
\includegraphics[width=\textwidth]{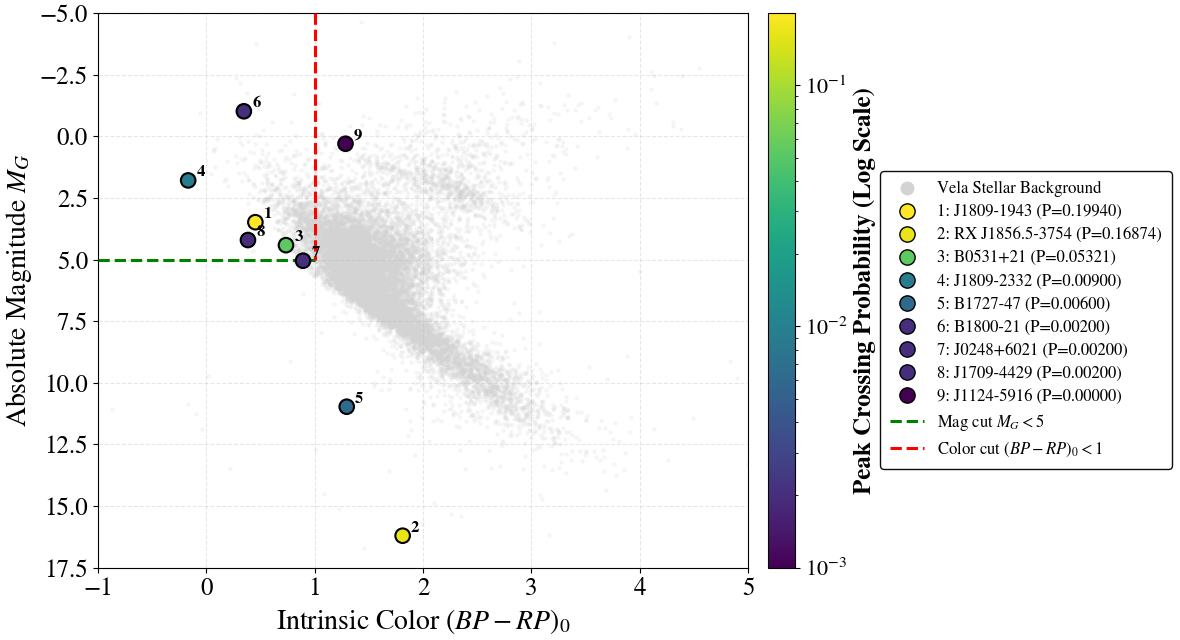}
\caption{Global 3D dust-corrected Hertzsprung--Russell diagram displaying the top kinematic crossing from the unfiltered \textit{Gaia}~DR4 run for each target pulsar with complete photometry (numbered circles $1\text{--}9$, colour-coded by logarithmic peak crossing probability) overlaid on a representative Galactic background field (grey dots). Dashed lines denote the intrinsic OB selection cuts ($M_G < 5.0$\,mag in green; $(BP-RP)_0 < 1.0$\,mag in red), illustrating the rejection of cool or red background interlopers such as RX\,J$1856.5-3754$'s top crossing (object~2, $M_G \approx 16.2$\,mag, $(BP-RP)_0 \approx 1.81$\,mag) and B$1727-47$'s top crossing (object~5). Object~3 corresponds to the Crab pulsar's own optical counterpart (CM\,Tau).}
\label{fig:global_hr}
\end{figure*}

\subsection{Observational systematics and caveat analysis} \label{subsec:systematics}
Before attributing the absence of unbound OB companions entirely to the astrophysical mechanisms outlined above, we must evaluate whether observational systematics could obscure genuine surviving companions:

\begin{enumerate}
    \item \textbf{Pulsar spin-down age uncertainties:} The tracing of backwards trajectories in our analysis depends on the pulsar characteristic ages ($\tau_c = P/2\dot{P}$). These assume magnetic dipole braking ($n=3$) and a birth spin period much shorter than the present value ($P_0 \ll P$). If a neutron star was born with $P_0 \approx P$, $\tau_c$ overestimates the true kinematic age by a factor of $\sim 2-5$, causing the backward integration to overshoot the true supernova epoch. Conversely, braking indices $n < 3$ or magnetic field emergence \citep[e.g.][]{Fieldemerge} may lead to underestimates. While systems associated with historical remnants (e.g. Crab, Vela, PSR~J0205+6449) have independently constrained ages, spin-down ages for older field targets carry systematic uncertainties.
    
    \item \textbf{Interstellar extinction and patchy dust in the Galactic midplane:} Several targets lie at $d \approx 2-6$\,kpc closely aligned with the Galactic plane ($|b| \lesssim 2^\circ$), traversing high dust columns ($A_G \gtrsim 2-4$\,mag). While we adopt 3D dust models (e.g. \texttt{Bayestar19}), dense, localized dust filaments unresolved by current maps could cause absorption to be underestimated. In such scenarios, an intrinsically luminous B star could appear artificially redder and fainter, potentially falling outside our photometric cuts. To directly test this possibility, we conducted an experiment disabling the Hertzsprung--Russell cuts entirely. As reported in Table~\ref{tab:filtering_stats} (Column `Unfiltered 3D MC Overlaps'), performing backward kinematic integration without photometric selection swamps the analysis with hundreds to thousands of chance geometric intersections per field ($>1,000-2,500$ in dense low-latitude sightlines). A prime example is the oldest system, RX\,J$1856.5-3754$ ($\tau \approx 460$\,kyr), where an unfiltered run yields a spurious crossing with $P_{\text{overlap}} = 16.87\,\%$ at $t = -410$\,kyr (analogous to the DR3 example shown in Fig.~\ref{fig:3d_j1856}). 3D dust-corrected photometry immediately unmasks this interloper as a cool, low-mass dwarf ($M_G \approx 16.2$\,mag). Because the spatial error ellipsoids expand over time, purely kinematic tracing without colour-magnitude constraints is statistically unviable in the Galactic disc, confirming that our broad photometric cuts are indispensable to suppress chance interlopers.
    
    \item \textbf{Astrometric reference-frame and proper-motion uncertainties:} Target pulsar proper motions compiled from the literature derive primarily from radio VLBI or pulse-timing astrometry. Systematic offsets between the radio reference frame and the optical \textit{Gaia}-CRF, or underestimated formal timing errors, could displace the projected centroids when extrapolated over tens of millennia.
    
    \item \textbf{Unconstrained line-of-sight velocities:} Because true radial velocities are unknown for isolated pulsars, we sample line-of-sight velocity distributions from characteristic supernova kicks. If a progenitor experienced an extreme natal kick directed almost entirely along the line of sight ($|v_r| \gtrsim 400-500$\,km\,s$^{-1}$), the 3D spatial separation would expand faster along the radial dimension than assumed in our nominal velocity bounds.

    \item \textbf{\textit{Gaia} DR4 \texttt{MissingPMParallax} known issue:} A subset of non-single stars in \textit{Gaia}~DR4 lack published parallax and proper-motion values in \texttt{gaiadr4.gaia\_source} due to the \texttt{MissingPMParallax} issue\footnote{\url{https://www.cosmos.esa.int/web/gaia/dr4-known-issues\#MissingPMParallax}}. Because our query requires complete five-parameter astrometric solutions with $\varpi / \sigma_\varpi > 5$ (Sect.~\ref{subsec:montecarlo}), our kinematic results are unaffected by missing parameters; however, any former companion that is itself part of an affected unresolved binary would be omitted from our initial catalogue query.
\end{enumerate}

While individual targets may be affected by these effects, our sample comprises 12 distinct pulsars spanning a wide range of distances ($0.1-6$\,kpc), Galactic environments, and independent age indicators. It is statistically improbable that all 12 systems suffer simultaneously from extreme age offsets, unresolved heavy obscuration, or pathological kick orientations. We therefore conclude that the observed deficit represents a genuine physical scarcity of massive runaway companions.

\section{Conclusions} \label{sec:conclusions}

We have developed a 3D probabilistic pipeline that combines \textit{Gaia}~DR4 astrometry with 3D interstellar dust extinction maps to systematically search for surviving companions of core-collapse supernovae around 12 young Galactic pulsars, comparing their properties with expectations from binary population synthesis. Our main conclusions are as follows:

\begin{enumerate}
    \item \textbf{False positive rejection and noise floor:} Applying our \textit{Gaia}~DR4 framework to the Vela pulsar (B$0833-45$) yields zero crossings for `Star A' ($P = 0\,\%$), with its DR4 parallax ($\varpi = 1.761 \pm 0.263$\,mas) discrepant with Vela at the $5.26\,\sigma$ level and independently confirming our VLT/X-shooter spectroscopic classification as an unrelated M4 dwarf. Around the Crab pulsar (B$0531+21$), the pipeline recovers the optical pulsar counterpart (CM\,Tau) at its exact historical age ($972$\,yr, $P = 5.32\,\%$) before excluding it. Rotational null tests ($90^\circ, 180^\circ, 270^\circ$) establish a background false-positive floor of $P_{\text{noise}} \approx 0.1\,\%\text{--}0.9\,\%$ in typical Galactic fields, reaching up to $P_{\text{noise}} = 53.30\,\%$ in the crowded inner-disc sightline of PSR\,J$1809-1943$.
    \item \textbf{Zero high-confidence companions:} After filtering against the 3D dust-corrected H--R diagram ($M_G < 5.0$, $(BP-RP)_0 < 1.0$) and calibrating against the local rotational noise floor, we report a total yield of zero (0) robust OB-type surviving companions across the 12 target systems, in contrast with theoretical expectations for a $\sim 50\,\%$ detection rate.
    \item \textbf{Theoretical deficit:} Finding 0 high-confidence companions when $\sim 6$ were theoretically expected \citep{chrimes2023detectability} reveals a pronounced tension with binary population synthesis models, indicating that surviving companions are systematically less massive, fainter, slower, or more likely to remain bound post-supernova than currently predicted.
\end{enumerate}

High-resolution optical spectroscopy with multi-object spectrographs such as WEAVE and 4MOST is required to measure radial velocities for field stars near pulsar trajectories, shrinking 3D backward-propagation uncertainties and enabling searches for surface chemical fingerprints (e.g. helium and CNO enrichment) characteristic of pre-supernova mass transfer. Coupled with high-precision radio timing and VLBI astrometry of young pulsars over longer temporal baselines, as well as future \textit{Gaia} Data Release~5 (DR5) astrometry and expanded radial-velocity catalogues, future iterations of this pipeline will further tighten constraints on disrupted massive binaries.

\begin{acknowledgements}
JB thanks the European Space Agency (ESA) for support through a Space Science Internship at ESTEC.

AAC acknowledges support from a European Space Agency (ESA) Research Fellowship in Space Science and the European Union (ERC, Starstruck, 101095973, PI Jonker).

This publication has emanated from research conducted with the financial support of Taighde \'Eireann – Research Ireland under Grant number 24/FFP-P/12959.

This work has made use of data from the European Space Agency (ESA) mission {\it Gaia} (\url{https://www.cosmos.esa.int/gaia}), processed by the {\it Gaia} Data Processing and Analysis Consortium (DPAC,
\url{https://www.cosmos.esa.int/web/gaia/dpac/consortium}). Funding for the DPAC has been provided by national institutions, in particular the institutions participating in the \textit{Gaia} Multilateral Agreement.

Based on observations made with ESO Telescopes at the La Silla Paranal Observatory under programme ID 115.28D1.

This research also made use of \texttt{PyGaia}, a Python toolkit for simulating and analyzing \textit{Gaia} data developed by the \textit{Gaia} DPAC community, alongside \texttt{Astropy} \citep{astropy2018}, \texttt{NumPy} \citep{numpy2020}, \texttt{SciPy} \citep{scipy2020}, and \texttt{matplotlib} \citep{matplotlib2007}.

\end{acknowledgements}

\bibliographystyle{aa}
\bibliography{biblio}

\end{document}